# Engineering Edge and Bulk Robustness in Quantum Spin Hall Insulators toward Higher-Temperature Operation

Guillaume Sigu[1,a)], Jonas Baumbach[2], Sebastian Krüger[2], Sabrina Estevam[2], Gérald Bastard[2,3], Cédric Bray[1], Christophe Consejo[1], Sandra Ruffenach[1], Laurent Bonnet[1], Frédéric Teppe[1], Jean-Baptiste Rodriguez[4], Eric Tournié[4], Sven Höfling[2], Fabian Hartmann[2], Benoit Jouault[1] and Manuel Meyer[2,b)]

[1] *Laboratoire Charles Coulomb (L2C), UMR 5221 CNRS-Université de Montpellier, Montpellier, France*

[2] *Julius-Maximilians-Universität Würzburg, Physikalisches Institut and Würzburg-Dresden Cluster of Excellence ctd.qmat, Lehrstuhl für Technische Physik, Am Hubland, 97074 Würzburg, Germany*

[3] *Physics Department, École Normale Supérieure, PSL 24 rue Lhomond, 75005 Paris, France*

[4] *Institut d’Electronique et des Systèmes (IES), UMR 5214 CNRS-Université de Montpellier, Montpellier, France*

Residual bulk conduction and finite edge backscattering lengths limit quantum spin Hall transport, particularly at elevated temperatures. We demonstrate that dielectric engineering and electrostatic control provide complementary routes to simultaneously strengthen edge transport and bulk insulation in InAs/GaInSb/InAs trilayer quantum wells. Replacing $SiO_2/Si_3N_4$ with $HfO_2$ as the gate dielectric yields longer edge backscattering lengths in Hall bars. Gate training increases these lengths by about 100 % for $SiO_2/Si_3N_4$ and 77 % for $HfO_2$, reaching 7.8 µm with $HfO_2$. Its benefits extend beyond edge transport: Corbino measurements reveal a fourfold higher maximum bulk resistivity at 4.2 K, with gains persisting to at least 80 K. Low-temperature data are consistent with variable-range hopping, whose training-dependent parameters suggest modified disorder-assisted conduction despite an unchanged bulk gap. These findings highlight two approaches to optimizing quantum spin Hall transport beyond band-gap engineering, offering a promising route toward robust operation at 77 K and above.

a) Email: guillaume.sigu@umontpellier.fr
b) Email: manuel.meyer@uni-wuerzburg.de

Realizing robust quantum spin Hall (QSH) transport [1–3] at temperatures approaching 77 K and in devices longer than a few micrometers remains a central challenge for topological electronics [4,5]. With their helical, spin-momentum-locked edge channels, QSH insulators offer a promising platform for low-dissipation electronics. Although evidence for QSH states and related edge transport has been reported across several material platforms at cryogenic temperatures [6–11], convincing transport demonstrations approaching liquid-nitrogen temperatures remain rare [9,12]. Establishing robust and reproducible QSH operation at or beyond liquid-nitrogen temperature (77 K), particularly in scalable semiconductor devices, would therefore mark a major milestone. Considerable progress has been made in increasing the inverted band gaps of QSH materials across different material platforms [13–18]. Nevertheless, a larger band gap alone does not guarantee robust QSH transport. Residual bulk conduction can shunt the helical edge channels [19–21], while their finite backscattering length limits transport over extended distances [12,19,22,23]. Electrostatic disorder is a particularly relevant factor in this context. Although helical edge states are protected against elastic backscattering from disorder as long as time-reversal symmetry is preserved [2,24], backscattering can still arise from charge puddles coupled to the edge channels [25–30], electron-electron interaction-mediated processes [31], and localized magnetic moments [19,32–35]. At the same time, disorder can influence residual bulk conduction through localized states and spatially inhomogeneous transport pathways [36–38]. The electrostatic environment surrounding the quantum well may therefore play an important role in determining both edge and bulk transport properties [39–42]. In particular, the gate dielectric can modify electrostatic screening and charge-trapping characteristics [43], while gate training can alter the local potential landscape through changes in trapped-charge configurations [12,21,44]. Previous studies have demonstrated that gate training can enhance edge transport in HgTe quantum wells [21,45] and increase the quantum scattering time in InAs/GaSb/InAs trilayer quantum wells (TQWs) [44]. Dual-gate electric-field tuning has also been shown to suppress parasitic bulk and edge conduction in quantum spin Hall insulators at cryogenic temperatures, while simultaneously modifying the band structure [46]. However, the influence of gate-dielectric selection on helical-edge backscattering and the extent to which gate training can suppress residual bulk conduction, particularly at elevated temperatures, remain insufficiently explored. InAs/GaInSb/InAs TQWs provide a suitable platform for exploring these additional degrees of control, combining a large inverted band gap with established growth and processing capabilities of III-V semiconductors [12,14,47–49].

Here, we quantify how dielectric selection and gate training affect separately resolved edge and bulk transport in topological insulators based on InAs/GaInSb/InAs TQWs. Multiprobe measurements reveal longer edge backscattering lengths with $HfO_2$ as a gate dielectric compared to $SiO_2/Si_3N_4$ in the least-trained, down-sweep and optimally trained states, and show that gate training increases the backscattering length for both dielectrics. Corbino measurements independently establish higher bulk insulation persisting to at least 80 K, while the extracted bulk gap remains approximately unchanged. These results identify dielectric engineering and electrostatic gate training as complementary means of improving edge transport and bulk insulation, both crucial for extending QSH device operation to higher temperatures.

To investigate the influence of the gate dielectric on helical-edge transport, we compare in Figure 1 two six-probe Hall bars fabricated from the same InAs/GaInSb/InAs TQW wafer, differing only in their gate dielectrics: $SiO_2/Si_3N_4$ and $HfO_2$ in Figures 1(a) and (b), respectively. The two dielectrics differ substantially in their relative permittivities, with estimated values of approximately 5–6 for $SiO_2/Si_3N_4$ [50] and 15–20 for $HfO_2$ [43]. In both devices, the distance between the longitudinal voltage probes is L = 30 µm and the channel width is W = 20 µm. The layer structures and Hall-bar geometry are shown in Figure 1, together with the band dispersion exhibiting an inverted gap of approximately 30 meV. We measure local and nonlocal four-probe resistances at T = 4.2 K while progressively training the devices by extending the gate-voltage sweeps to more negative minimum voltages $V_{g,min}$ (see Supporting Information for details on the training procedure).

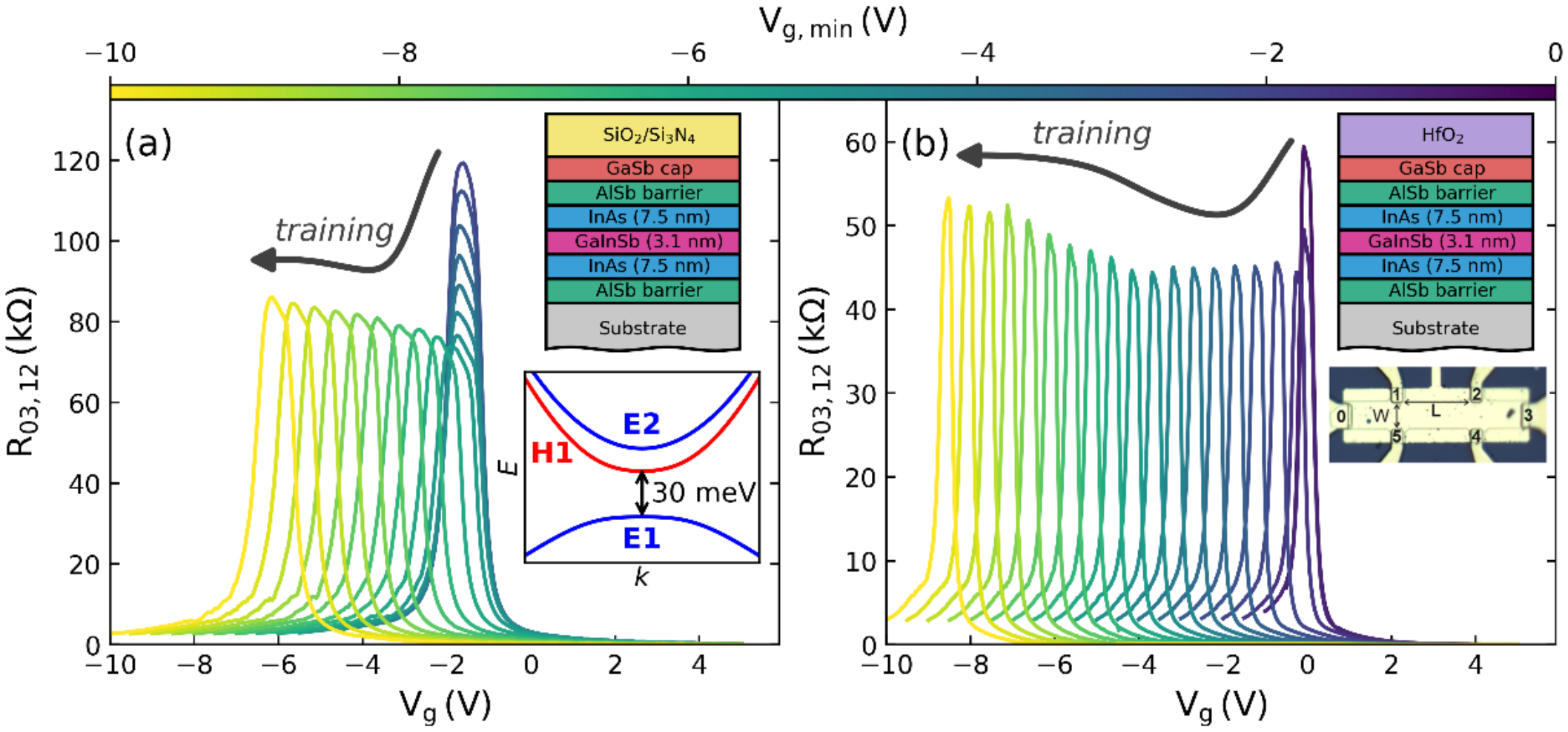

**Figure 1. Gate training of Hall bars with different gate dielectrics.** Four-probe resistance $R_{03,12}$ versus gate voltage $V_g$ for devices with (a) $SiO_2/Si_3N_4$ and (b) $HfO_2$ gate dielectrics at 4.2 K. Colors indicate the minimum gate voltage $V_{g,min}$ of successive training cycles, and arrows show the training direction. Schematics illustrate the layer structures of both devices fabricated from the same wafer. Insets show (a) the calculated band dispersion with a 30 meV inverted gap, and (b) an optical image of a Hall bar with contact labels (0-5), voltage-probe separation L = 30 µm and width W = 20 µm.

Figure 1 shows the four-probe resistance $R_{03,12}$ of the two Hall bars during successive gate-training cycles. In both devices, training shifts the maximum resistance toward more negative gate voltages and strongly modifies its magnitude. The peak resistance initially decreases from approximately 120 to 74 kΩ for $SiO_2/Si_3N_4$ and from 60 to 44 kΩ for $HfO_2$, before increasing again with further training. Notably, the $HfO_2$ device exhibits a consistently lower peak resistance throughout the training sequence. While the shift of the resistance maximum is consistent with charge trapping [21,44], the reduction in its magnitude suggests enhanced edge conduction, provided that the bulk remains insulating. However, since the measured resistance can contain contributions from both edge and bulk transport, a quantitative separation is required.

To separate edge and bulk contributions, we apply the multiprobe analysis of Ref. [19] to the measurements presented in Figure 1, complemented by additional nonlocal resistance measurements acquired during the same gate-training cycles at 4.2 K. The four-probe resistances measured at each gate voltage are fitted simultaneously with a model of a two-dimensional bulk sheet of conductivity $\sigma_b$ bordered by edge channels of edge conductivity $G_e$, with local and nonlocal configurations depending differently on the two parameters. For diffusive helical edges, the backscattering length follows as $\lambda = G_e \cdot h/e^2$. We first verify that bulk conduction is negligible near the charge neutrality point in both devices (bulk conductance is about 1 % or less of the edge conductance, Fig. S1). For the $SiO_2/Si_3N_4$ device, a single $G_e$ reproduces all configurations, indicating homogeneous edges. The larger uncertainties for the $HfO_2$ device in Fig. 2(b) reflect a slight variation in $\lambda$ between individual edge segments. With successive training cycles, $\lambda$ increases from (3.0 ± 0.4) to (5.2 ± 0.1) μm for $SiO_2/Si_3N_4$ and from (5.0 ± 0.9) to (7.8 ± 0.9) μm for $HfO_2$, before decreasing again. In contrast, the mean down-sweep values remain approximately constant at (2.6 ± 0.2) and (4.4 ± 0.9) μm, respectively. Relative to these down-sweep values, the optimized up-sweeps yield increases of approximately 100 % and 77 %. Importantly, $HfO_2$ exhibits longer backscattering lengths than $SiO_2/Si_3N_4$ in all three states: at the optimum (7.8 versus 5.2 μm), after the first training cycle (5.0 versus 3.0 μm), and in the down sweeps (4.4 versus 2.6 μm).

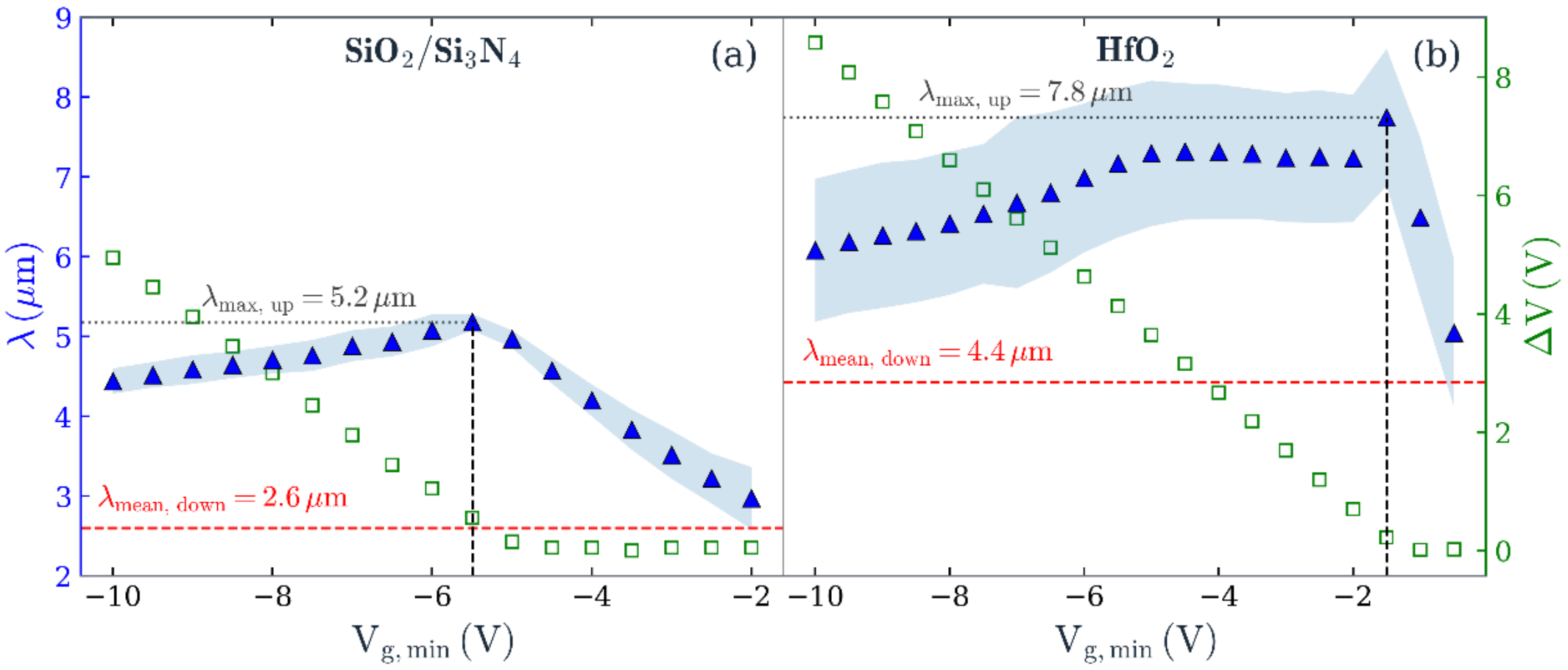

**Figure 2. Gate-training dependence of the edge backscattering length for different gate dielectrics.** Edge backscattering length $\lambda$ (triangles, left axis) and hysteresis width $\Delta V$ of the resistance maximum (open squares, right axis) as a function of $V_{g,min}$ for Hall bars with (a) $SiO_2/Si_3N_4$ and (b) $HfO_2$ gate dielectrics, extracted from the up sweeps with the multiprobe analysis. The shaded areas show the uncertainty of the fit, which is larger for $HfO_2$ because its edges are inhomogeneous. Horizontal dotted and dashed lines indicate the maximum $\lambda$ (5.2 µm in (a), 7.8 µm in (b)) and the mean value obtained from the down sweeps (2.6 µm in (a), 4.4 µm in (b)), respectively. Vertical dashed lines mark the maximum $\lambda$ and the onset of an increasing hysteresis width.

The nonmonotonic evolution of $\lambda$ correlates closely with the hysteresis width $\Delta V$, defined as the separation of the resistance-peak positions in the down and up sweeps of the same training cycle. For both dielectrics, $\lambda$ initially increases while $\Delta V$ is approximately zero, whereas the subsequent development of pronounced hysteresis is accompanied by a reduction in $\lambda$. This common behavior points to two competing processes: one that improves helical-edge transport, plausibly through a favorable rearrangement of trapped charges and the local potential landscape, and another, associated with increasing hysteresis, that counteracts this improvement. While an improvement is observed for both dielectrics, the onset and evolution of the opposing contribution depend on the oxide [51–53]. This competition is particularly apparent for $HfO_2$, where $\lambda$ shows additional variations and a secondary local maximum (around $V_{g,min} = -5$ V). Although the precise microscopic origin of the hysteresis remains unresolved, the correlation between hysteresis and the reduction of $\lambda$ suggests that reducing hysteresis may allow further increases of the edge backscattering length.

The larger $\lambda$ observed with $HfO_2$ suggests that the dielectric environment provides an additional degree of control over helical-edge transport. One possible contribution is the modification of the Coulomb potential generated by charged defects. For a given electrostatic disorder, a higher oxide permittivity, as found in $HfO_2$, suppresses more effectively Coulomb-potential fluctuations [36,54], potentially modifying the energy alignment, occupation, and coupling of localized states involved in edge backscattering. Similarly, dielectric screening can weaken electron–electron interactions along the helical edge, as experimentally demonstrated in $WTe_2$ quantum spin Hall systems [55]. A reduction in the effective Coulomb interaction shifts the Luttinger parameter $K$ towards its noninteracting limit of unity, potentially modifying interaction-enhanced backscattering [56]. These two consequences of dielectric screening could influence edge transport without changing the intrinsic defect density. Their relative contributions remain unclear, since the actual electrostatic environment depends on the full multilayer structure, the metallic gate, and the etched mesa geometry. We now investigate whether gate training can also influence residual bulk conductivity, the key limitation for higher-temperature quantum spin Hall operation.

To investigate whether gate training also raises bulk resistivity at elevated temperatures, we study a Corbino disk, whose geometry allows bulk transport to be measured independently of edge conduction. The device was fabricated from a different wafer than the previous Hall bars, with a calculated inverted gap of 39 meV instead of 30 meV. It employs an $HfO_2$ gate dielectric, which yielded the longest edge backscattering length in the Hall-bar devices. Assuming negligible contact resistance, the bulk sheet resistivity is obtained from $\rho_b = 2\pi R/\ln(D_2/D_1)$, where $D_1 = 300$ μm and $D_2 = 800$ μm are the inner and outer diameters of the Corbino disk and $R$ is the measured resistance. We investigate the effect of gate training over a temperature range from 4.2 K to 95 K (the activation gap in Fig. 4(c) is extracted from data up to 110 K).

Figure 3 shows the bulk resistivity as a function of gate voltage at three representative temperatures, normalized to the maximum of the untrained down-sweep at each temperature. As can be seen, gate training increases the maximum bulk resistivity at all temperatures shown. This evolution mirrors that of the Hall-bar resistance: the Corbino resistance initially increases and then partially decreases before saturating at more negative training voltages, whereas the Hall-bar resistance first decreases and then partially increases. In both cases, gate training first improves the transport property of interest. At 4.2 K, the maximum bulk resistivity increases by approximately a factor of four, while a gain of more than a factor of two persists at 60 K.

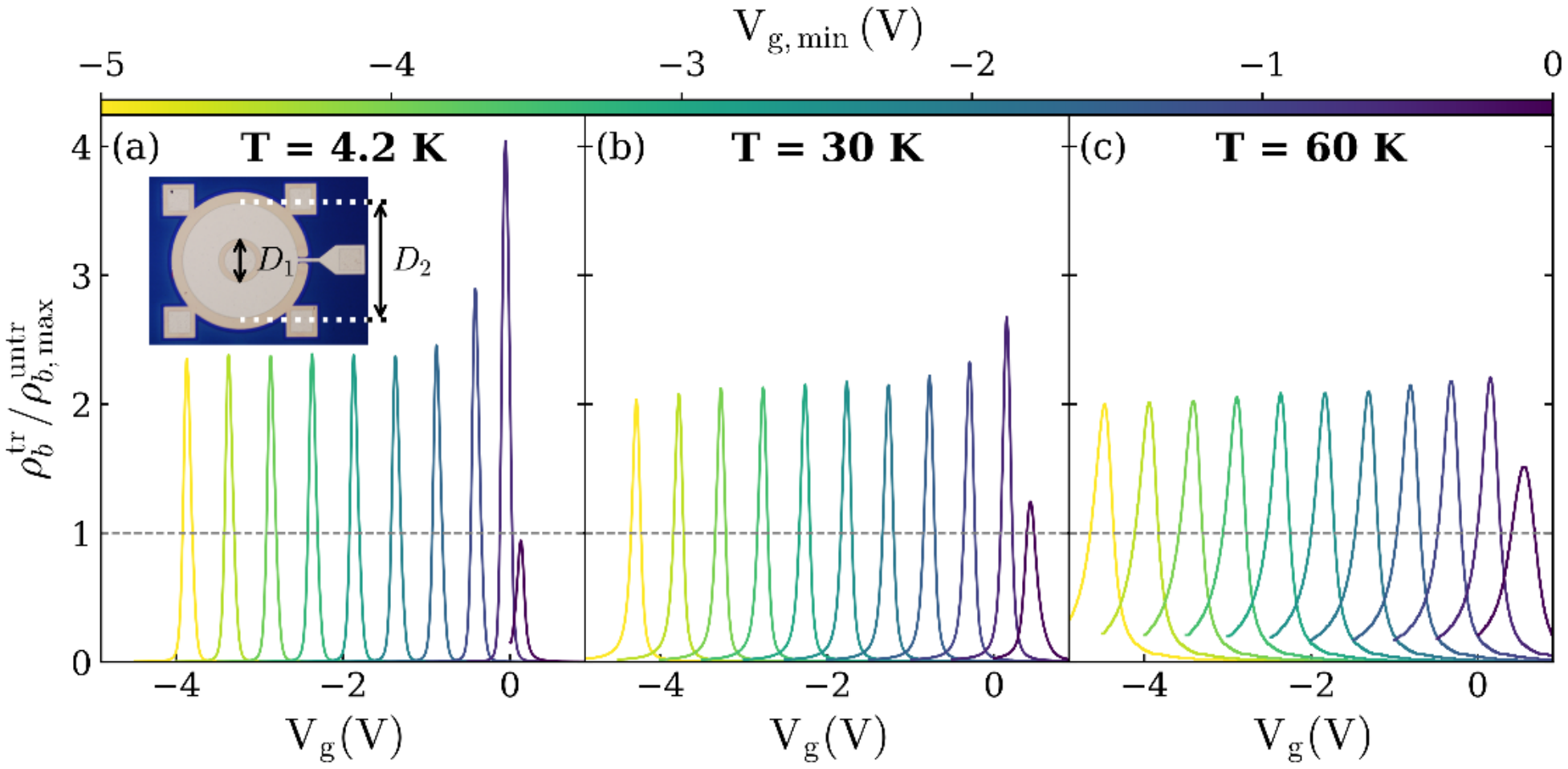

**Figure 3.** Bulk sheet resistivity of a Corbino disk versus gate voltage Vg at (a) 4.2 K, (b) 30 K, and (c) 60 K, normalized at each temperature to the maximum of the first, untrained down-sweep (not shown). The dashed gray line marks this reference value (equal to 1). Colors indicate Vg,min of successive training cycles. Gate training raises the bulk resistivity even at elevated temperatures. Inset in (a): the Corbino disk device.

To further investigate the temperature dependence of this enhancement, we analyze the maximum bulk resistivity over the full measured temperature range in Figure 4. Figure 4(a) shows the temperature dependence of the maximum bulk resistivity for different gate-training conditions between 4.2 and 95 K. While the bulk resistivity decreases with increasing temperature for all training states, gate training provides a substantial enhancement throughout the investigated temperature range. This is further illustrated in Fig. 4(b), where the maximum bulk resistivity after training is compared with that of the untrained down-sweep. Gate training increases the maximum bulk resistivity by approximately 300 % at 4.2 K, 120 % at 60 K, and 60 % at 80 K. Although the relative effect decreases with increasing temperature, it remains observable throughout the whole measured temperature range. Importantly, the extracted bulk gap energy remains approximately unchanged upon gate training and close to the calculated value of 39 meV (Fig. 4(c)). Corbino measurements thus directly establish improved bulk insulation persisting to elevated temperatures without a corresponding change in the extracted gap, consistent with suppressed disorder-assisted conduction.

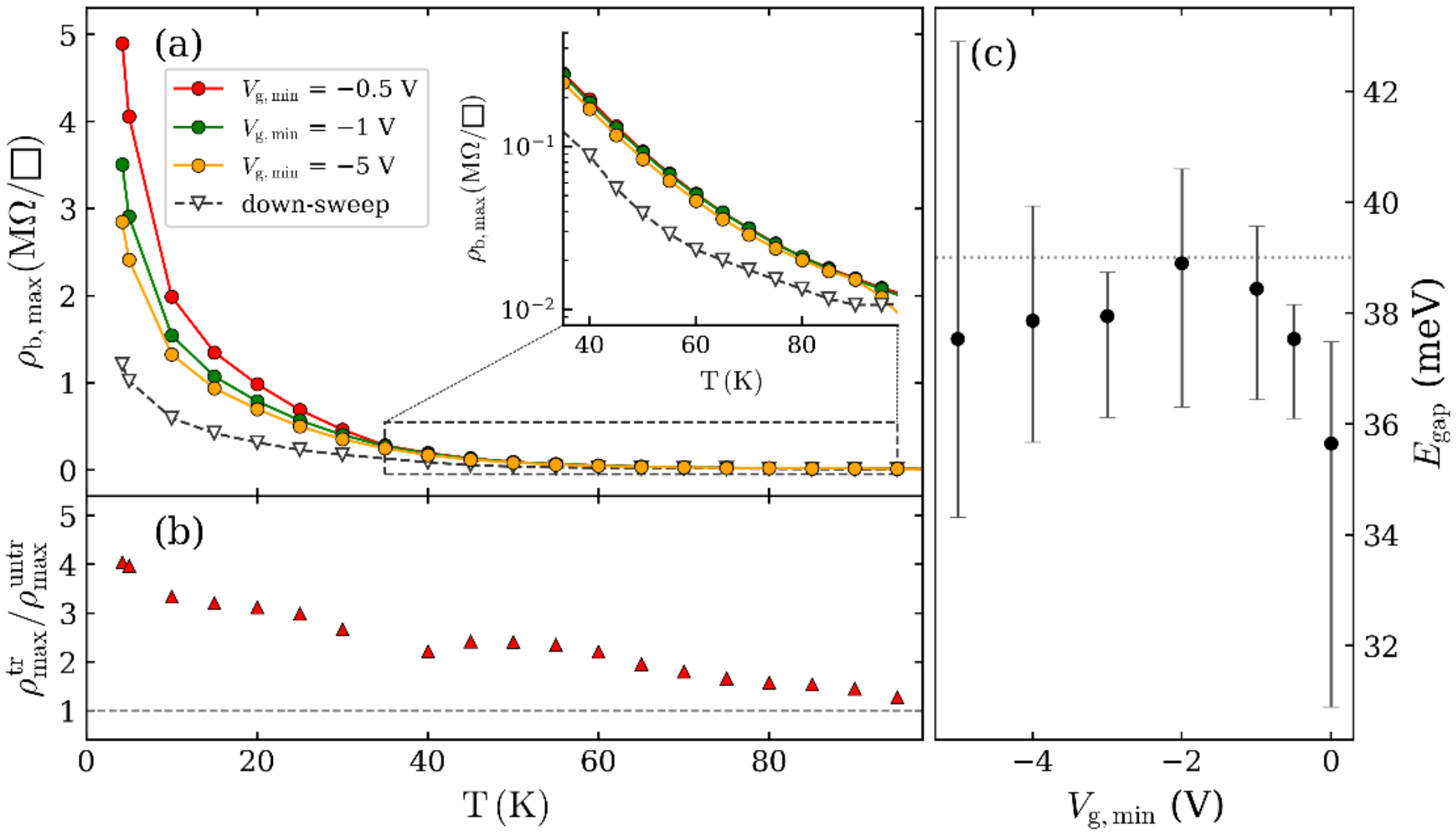

**Figure 4.** (a) Maximum bulk resistivity $\rho_{b,max}$ of the Corbino disk versus temperature for $V_{g,min}$ = −0.5 V, −1 V and −5 V. Open triangles indicate the untrained down-sweep. Inset: semilogarithmic presentation of the 35–95 K range. (b) Ratio of $\rho_{b,max}$ for $V_{g,min}$ = −0.5 V to that of the untrained down-sweep. (c) Activation gap $E_{gap}$ extracted from the Arrhenius slope of $\ln \rho_{b,max}$ versus 1/T for each $V_{g,min}$, from fits over the 80–110 K range (beyond the range shown in (a) and (b)). Error bars show the spread of $E_{gap}$ obtained when the fit window is shifted by up to ±3 data points; the symbol is the mean of these fits. For $V_{g,min}$ = −4 and −5 V, the maximum resistance leaves the gate-voltage range at high temperature and the fit relies on fewer points. The dotted line indicates the calculated gap (39 meV).

At elevated temperatures, increasing gate-voltage hysteresis may contribute to the reduced gain, as different electrostatic configurations become increasingly difficult to access and identify [12]. Previous experimental and theoretical studies have shown that electrostatic disorder can compromise bulk insulation [36,57], highlighting the relevance of electrostatic control [46,58]. Furthermore, gate training has been shown to modify disorder-related scattering [44].

To gain further insight into the mechanisms governing residual bulk conduction, we analyze additional low-temperature measurements of the Corbino device between 2 and 10 K, acquired with finer temperature steps. As shown in Fig. 5(a), the temperature dependence is well described by two-dimensional Mott variable-range hopping, $\rho_b = \rho_0 \exp[(\frac{T_M}{T})^{\frac{1}{3}}]$ [59,60], although Efros–Shklovskii (ES) hopping also provides acceptable fits over this limited temperature range [61] (see also Supporting Information).

The extracted characteristic Mott temperature $T_M$ and resistivity prefactor $\rho_0$ are shown in Figs. 5(b) and 5(c), respectively. Compared with the untrained down-sweep ($T_M$ ≈ 97 K, $\rho_0$ ≈ 2.1 $h/e^2$), gate training increases $T_M$, reaching a maximum of approximately 166 K at $V_{g,min}$ = −1 V. At this training voltage, $\rho_0$ also reaches its maximum of approximately 5.6 $h/e^2$ (owing to the different cooldown, the training sequence is shifted with respect to Fig. 4, where the maximum resistivity is reached at $V_{g,min} = -0.5$ V). For more negative training voltages, $T_M$ decreases and saturates at 125–130 K, while $\rho_0$ stays around 4–4.5 $h/e^2$.

Within both hopping frameworks, the estimated localization lengths are relatively large. For ES hopping, assuming a given effective dielectric constant yields $\xi \approx 250–350$ nm. For Mott hopping, assuming that the density of localized states near the Fermi level is predominantly determined by gate screening yields $\xi \approx 300–400$ nm (see Supporting Information). Although these estimates depend on the underlying model assumptions, they substantially exceed the characteristic decay length of a state in an intact gap, $\hbar v/\Delta \approx 20–25$ nm [36,62], where $\Delta \approx 20$ meV is half the inverted gap and $v$ the band velocity. This comparison may favor a picture of charge-carrier hopping between extended electron and hole puddles separated by narrow tunnel barriers, as described in Ref. [36], rather than hopping between isolated mid-gap impurity states.

In both frameworks, gate training increases the characteristic hopping temperature, which reaches its maximum at $V_{g,min} = -1$ V. Since $k_B \, \mathrm{T}_M = 13.8/(\mathrm{g}\xi^2)$ for Mott hopping [60] and $k_B \, \mathrm{T}_{ES} = 6.2\mathrm{e}^2/(\kappa\xi)$ for ES hopping [63], the observed increase may reflect a reduction of the localization length and hence weaker tunnel coupling between localized states, provided that $g$ and $\kappa$ remain approximately unchanged upon training in the respective models. These observations are consistent with a rearrangement of trapped charges that modifies the electrostatic potential landscape, and potentially the spatial and energetic configuration of electron and hole puddles. Further investigations would be required to establish the microscopic origin of these changes.

The increase in the resistivity prefactor $\rho_0$ further contributes to the suppression of bulk conduction. However, since $\rho_0$ is non-universal and depends on the microscopic details of the hopping process, we refrain from attributing its variation to a specific mechanism.

Although the hopping analysis is restricted to low temperatures, the underlying changes in the electrostatic disorder landscape are expected to influence bulk transport at higher temperatures, where additional conduction mechanisms become relevant.

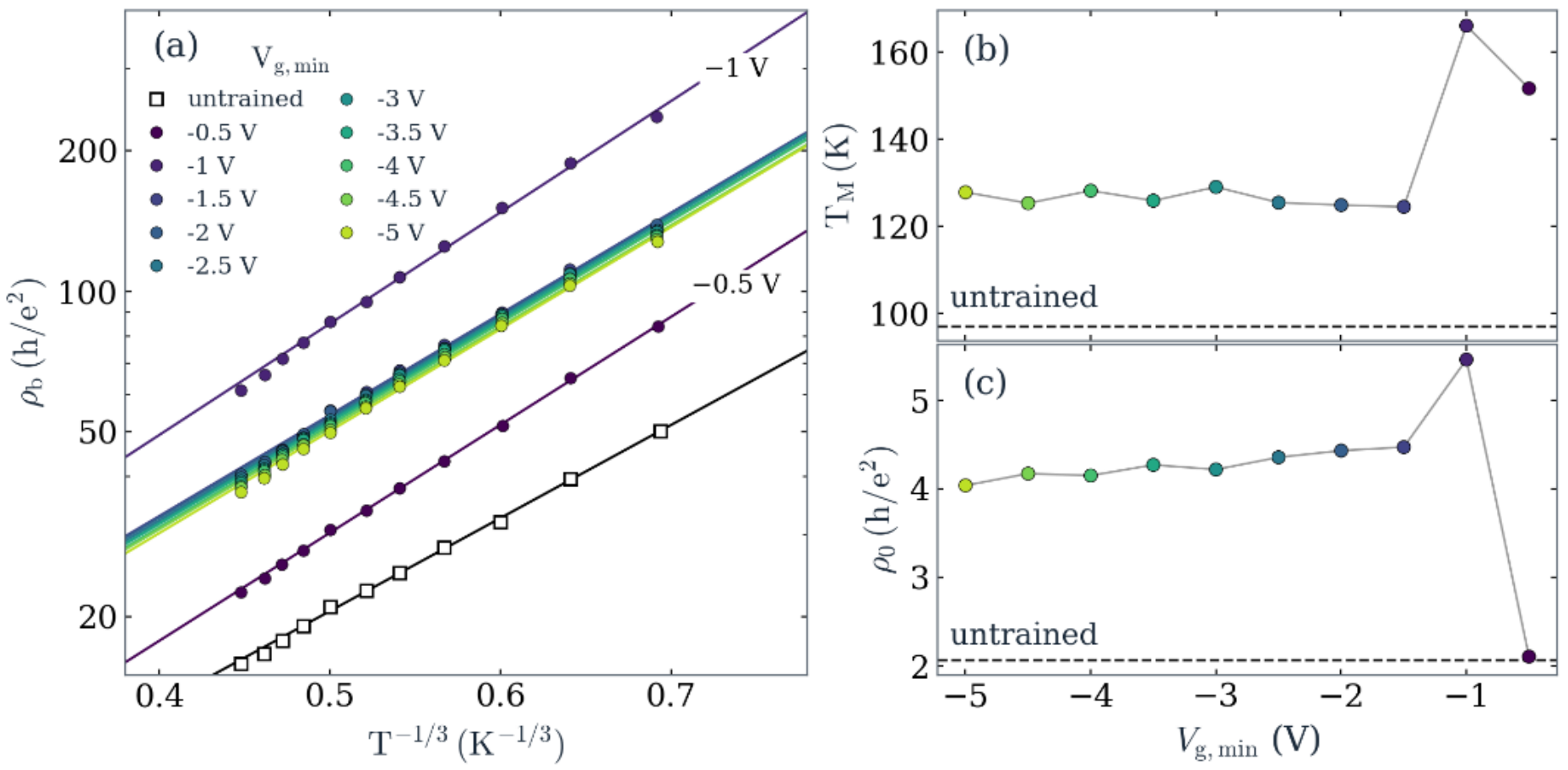

**Figure 5.** (a) Maximum bulk resistivity $\rho_b$ of the up-sweeps as a function of $T^{-1/3}$ for different minimum training voltages $V_{g,min}$ between 2 and 10 K. Solid lines represent fits to two-dimensional Mott variable-range hopping, $\rho_b = \rho_0 \exp[(\frac{T_M}{T})^{\frac{1}{3}}]$. Open squares indicate the untrained down-sweep. (b) Characteristic Mott temperature $T_M$ and (c) resistivity prefactor $\rho_0$ extracted from the fits as a function of $V_{g,min}$. Horizontal dashed lines indicate the corresponding values obtained from the untrained down-sweep. The data in this figure were acquired during a different cooldown than those in Fig. 4, which shifts the training sequence: the maximum $\rho_{b,max}$ occurs at $V_{g,min} = -0.5$ V in Fig. 4 and at −1 V here, so that the two figures should be compared qualitatively.

Taken together, the improvements in edge transport and bulk insulation suggest that electrostatic disorder plays an important role in limiting both transport channels in quantum spin Hall insulators, despite their distinct underlying transport mechanisms.

In conclusion, our results establish dielectric engineering and electrostatic gate training as complementary routes to simultaneously improving edge transport and bulk insulation in quantum spin Hall devices, even at elevated temperatures. Hall-bar measurements show substantially longer edge backscattering lengths with $HfO_2$ than with $SiO_2/Si_3N_4$ in the least-trained, down-sweep and optimally trained states. Gate training increases the backscattering length by approximately 100 % and 77 % for the two dielectric stacks, reaching maximum values of 5.2 µm with $SiO_2/Si_3N_4$ and 7.8 µm with $HfO_2$. The training-induced improvement continues until pronounced gate-voltage hysteresis develops, suggesting that further gains may be achievable through improved dielectric quality and interface passivation.

Beyond its established benefit for edge transport, gate training also improves bulk insulation, as directly demonstrated by Corbino measurements. The maximum bulk resistivity increases by up to 300 % at 4.2 K, with an enhancement of approximately 60 % persisting at 80 K. This enhancement occurs at an approximately unchanged extracted bulk gap. The low-temperature resistivity is consistent with variable-range hopping, and the training-induced changes in the hopping parameters suggest a modification of the underlying electrostatic disorder landscape. The suppression of residual bulk conduction is particularly important for extending robust QSH transport to higher temperatures.

The sample with the smaller calculated inverted gap of 30 meV exhibits a higher residual bulk resistivity than the sample with a 39 meV gap (Table S1, Supporting Information). Although this comparison does not isolate the influence of gap size, it further illustrates that a larger inverted gap alone does not guarantee better bulk insulation. Alongside continued improvements in material quality, dielectric selection during fabrication and electrostatic conditioning afterwards offer a promising route towards robust and reproducible QSH device operation at 77 K and above in this material system. These approaches may also be applicable to other QSH and topological-insulator systems in which electrostatic disorder limits transport.

## Acknowledgements

We acknowledge financial support from the DFG within the project HO 5194/19-1 and through the Würzburg-Dresden Cluster of Excellence on Complexity and Topology in Quantum Matter – ctd.qmat (EXC 2147, project-id 390858490). We also acknowledge financial support by the French Agence Nationale pour la Recherche (Cantor project, ANR-23-CE24-0022, Equipex HYBAT, ANR-21-ESRE-0026), the Occitanie region (Emergence 2024 NITRO project) and the French State (France 2030, I-SITE Montpellier Excellence Program, EXPLORE#8). We warmly thank Bertrand Mongellaz and Guilhem Taly (Laboratoire du Froid, UAR ICS, Université de Montpellier) for their valuable technical expertise and assistance with the cryogenic infrastructure.

# Supporting information for Engineering Edge and Bulk Robustness in Quantum Spin Hall Insulators toward Higher-Temperature Operation

Guillaume Sigu[1,a)], Jonas Baumbach[2], Sebastian Krüger[2], Sabrina Estevam[2], Gérald Bastard[2,3], Cédric Bray[1], Christophe Consejo[1], Sandra Ruffenach[1], Laurent Bonnet[1], Frédéric Teppe[1], Jean-Baptiste Rodriguez[4], Eric Tournié[4], Sven Höfling[2], Fabian Hartmann[2], Benoit Jouault[1] and Manuel Meyer[2,b)]

*[1]Laboratoire Charles Coulomb (L2C), UMR 5221 CNRS-Université de Montpellier, Montpellier, France*

*[2]Julius-Maximilians-Universität Würzburg, Physikalisches Institut and Würzburg-Dresden Cluster of Excellence ctd.qmat, Lehrstuhl für Technische Physik, Am Hubland, 97074 Würzburg, Germany*

*[3]Physics Department, École Normale Supérieure, PSL 24 rue Lhomond, 75005 Paris, France*

*[4]Institut d’Electronique et des Systèmes (IES), UMR 5214 CNRS-Université de Montpellier, Montpellier, France*

## S1. Samples and devices

The two heterostructures, denoted wafer A and wafer B, were grown by molecular beam epitaxy (MBE) on (001)-oriented n-type GaSb substrates [1]. In both, the active region is an $InAs/Ga_{0.68}In_{0.32}Sb/InAs$ trilayer quantum well between two 40 nm AlSb barriers, capped by 5 nm of GaSb, with a 10-period GaSb/AlSb superlattice below the lower barrier. The layer sequence of wafer A is shown in Fig. 1 of the main text. The two wafers differ in the quantum-well thicknesses and in the buffer layers.

*Wafer A.* The quantum well consists of 7.5 nm InAs, 3.1 nm $Ga_{0.68}In_{0.32}Sb$ and 7.5 nm InAs, which gives an inverted gap of 30 meV. The buffer, in order of growth, consists of 200 nm n-GaSb followed by 1500 nm AlSb. Two Hall bars were fabricated from this wafer, with a distance L = 30 µm between the longitudinal voltage probes a width W = 20 µm and six contacts. Their gate dielectrics are about 100 nm of $SiO_2/Si_3N_4$ (superlattice with 10 periods and equal thicknesses of $SiO_2$ and $Si_3N_4$) and about 75 nm of $HfO_2$.

*Wafer B.* The quantum well consists of 8.5 nm InAs, 2.8 nm $Ga_{0.68}In_{0.32}Sb$ and 8.5 nm InAs, which gives an inverted gap of 39 meV . The buffer, in order of growth, consists of 180 nm n-GaSb and 20 nm undoped GaSb, 500 nm AlSb, a 50-period $AlSb/Al_{0.77}In_{0.23}Sb$ (3/1.5 nm) superlattice and 100 nm of undoped AlSb. A Corbino disk and a Hall bar were fabricated from this wafer. The Corbino disk has inner and outer diameters $D_1$ = 300 µm and $D_2$ = 800 µm and uses about 75 nm of $HfO_2$ as gate dielectric. A Hall bar was also fabricated from this wafer for comparison with the Corbino disk (Section S4). It has the same geometry as those of wafer A, L = 30 µm, W = 20 µm.

## S2. Gate training procedure and measurement conditions

The gate training procedure is the same for all data sets. Starting from a pristine state, the gate voltage $V_g$ is swept from $V_{g,max}$ = +5 V down to a minimum value $V_{g,min}$ and back up to $V_{g,max}$. $V_{g,min}$ is then lowered by 0.5 V and the cycle is repeated. Unless stated otherwise, the data shown are taken during the up sweeps, after the device has experienced $V_{g,min}$. For the Hall bars, $V_{g,min}$ is lowered from −2 V to −10 V for the $SiO_2/Si_3N_4$ device and from 0 V to −10 V for the $HfO_2$ device; for the Corbino disk, from 0 V to −5 V.

The Hall bars were measured at 4.2 K with a DC current of 100 nA. For the Corbino disk, the training procedure was repeated at temperatures between 4.2 K and 110 K. Before each change of temperature, the gate voltage was returned to 0 V, and the training procedure was then repeated at the new temperature. The resistance of the Corbino disk was measured with lock-in technique, using an excitation current of 10nA at a frequency of 10 Hz.

## S3. Multiprobe analysis

*Principle.* We separate the bulk and edge contributions using the multiprobe analysis of Ref. [2]. At each gate voltage, we measure local and nonlocal four-probe resistances on the six-contact Hall bar (contacts 0–5, Fig. 1(b) of the main text). The configurations used are $R_{03,12}$, $R_{15,24}$, $R_{14,23}$, and $R_{14,25}$ for $SiO_2/Si_3N_4$ sample and in addition $R_{01,32}$, $R_{01,34}$, $R_{03,54}$ and $R_{14,05}$ for the HfO2 sample. The device is modeled as a two-dimensional bulk sheet of conductivity $\sigma_b$, bordered along the bar perimeter by one-dimensional edge channels of conductance per unit length $G_e$, with the contacts acting as reservoirs. For given ($\sigma_b$, $G_e$), the model gives every four-probe resistance. Local configurations are dominated by current flowing along the channel. Nonlocal configurations probe how far the current spreads away from the source contacts, over a length set by $G_e/\sigma_b$. Because the two types depend differently on $\sigma_b$ and $G_e$, fitting all configurations simultaneously by least squares determines both parameters at each gate voltage. The fit is weighted by the inverse of each measured resistance, so that low-resistance configurations such as $R_{03,12}$ contribute as much as the others. Their uncertainties follow from the covariance matrix of the fit. For diffusive helical edges, an edge segment of length l has a resistance $(h/e^2)·l/\lambda$, so the backscattering length is $\lambda = (h/e^2)·G_e$.

*Comparison of bulk and edge contributions.* To compare the two channels directly, Fig. S1 shows the bulk conductance of the channel, $G_b = \sigma_b W/L$, and the conductance of the two edges, $G_{edges} = 2G_e/L$, both in µS (W = 20 µm, L = 30 µm), for $V_{g,min}$ = -5 V. Near the charge neutrality point, $\sigma_b$ drops below the sensitivity of the fit, about 0.2 µS ($G_b \approx 0.13$ µS). $G_{edges}$

stays at about 13 µS ($SiO_2/Si_3N_4$) and about 19 µS ($HfO_2$), so the bulk contribution is about 1 % or less for each device. $\lambda$ is extracted at the CNP, inside this window.

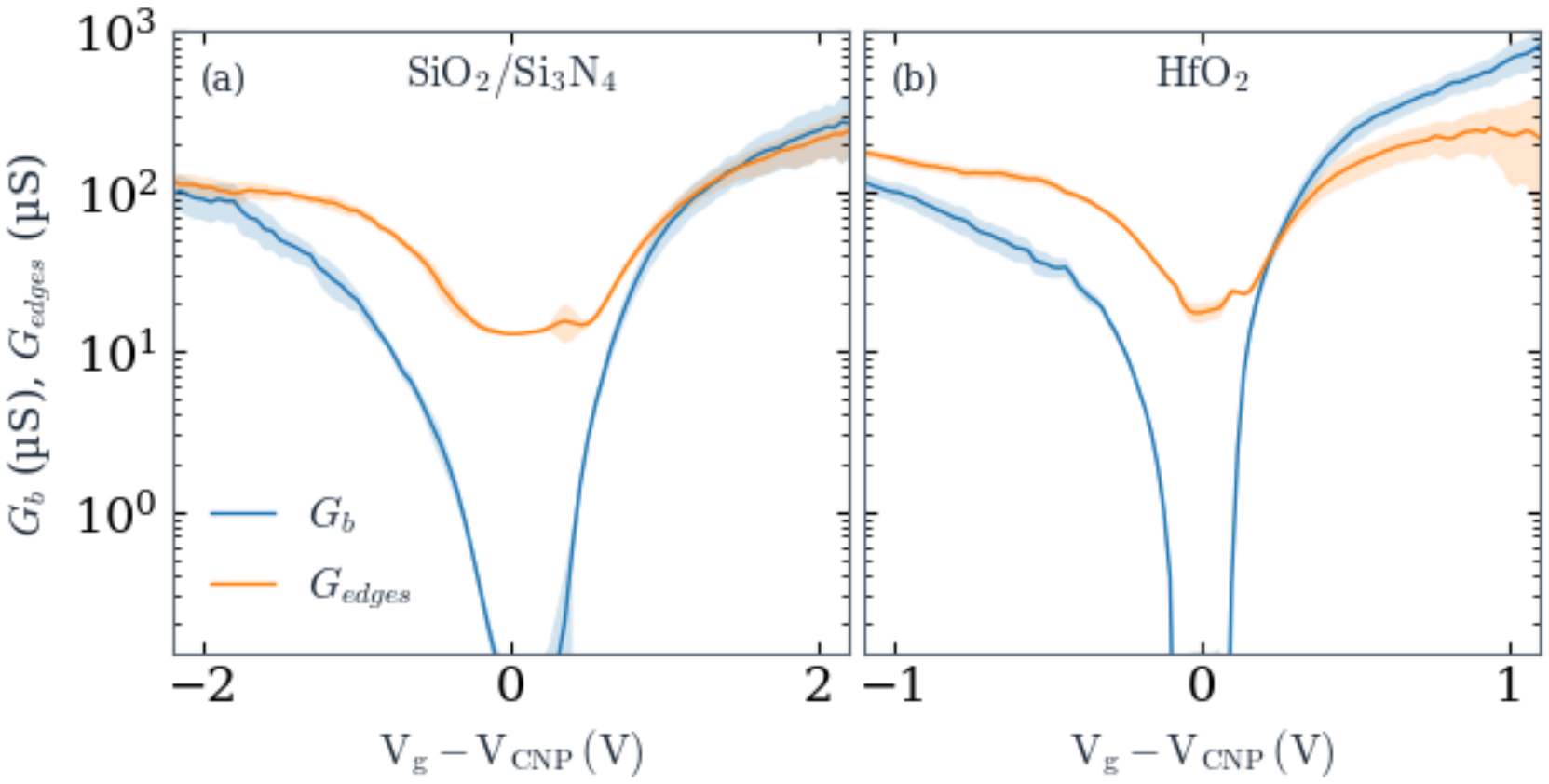

**Figure S1.** Bulk conductance $G_b$ (blue) and edges conductance $G_{edges}$ (orange) obtained from the multiprobe analysis as a function of $V_g - V_{CNP}$, for the Hall bars with (a) $SiO_2/Si_3N_4$ and (b) $HfO_2$ as gate dielectric and for $V_{g,min}$ = -5 V. $V_{CNP}$ is the gate voltage at maximum resistance. Shaded areas show the uncertainties derived from the covariance matrix of the fit.

## S4. Bulk resistivity of the different wafer materials and devices

To assess whether the gap limits the bulk resistivity, we compare the bulk resistivity in the middle of the bulk gap at T = 4.2 K for the four devices measured: two Hall bars from wafer A (inverted gap of 30 meV), and a Hall bar and the Corbino disk from wafer B (39 meV). All values are taken at the same minimum gate voltage, $V_{g,min}$ = -5V, so that the devices are compared in the same training state. For the Hall bars, the bulk resistivity $\rho_b = 1/\sigma_b$ is deduced from the multiprobe analysis (Section S3). For the Corbino disk, it is measured directly.

The results are listed in Table S1. On the same wafer, the multiprobe analysis of the Hall bar agrees with the direct measurement on the Corbino disk, which supports the multiprobe extraction.

Despite different gaps and gate dielectrics, the bulk resistivities of all devices lie between about 3 and 6 MΩ/□. However, the two devices of wafer A with a smaller gap than Wafer B, have even higher values of bulk resistivity. While this was extracted at low temperatures of T = 4.2 K, this will also influence the bulk resistivities at elevated temperatures. Especially as in the investigated temperature range the thermal energy $k_BT \approx 9.5$ meV which corresponds approximately to 1/3 $E_{gap}$ (Wafer A) and 1/4 $E_{gap}$ (Wafer B). While the gap energy still is important to maximize for higher-temperature operation, the main limiting factor to at least achieve the quantum spin Hall effect reproducibly around the temperature of liquid nitrogen ($T = 77$ K) is the material quality in these systems.

| Wafer | Gap (meV) | Device | Gate dielectric | $\rho_{b,max}$ ($M\Omega/\square$) |
| --- | --- | --- | --- | --- |
| A | 30 | Hall bar 1 | $SiO_2/Si_3N_4$ | 5.9 |
| A | 30 | Hall bar 2 | $HfO_2$ | 5.8 |
| B | 39 | Hall bar 3 | $HfO_2$ | 3.3 |
| B | 39 | Corbino | $HfO_2$ | 2.9 |

**Table S1.** Maximum bulk resistivity at 4.2 K. For the Hall bars, $\rho_{b,max} = 1/\sigma_b$ is deduced from the multiprobe analysis. For the Corbino disk, $\rho_{b,max}$ is measured directly.

## S5. Low-temperature hopping: Mott versus Efros–Shklovskii regime

Between 2 and 10 K, the maximum bulk resistivity of the up sweeps is described by two-dimensional variable-range hopping, $\rho_b = \rho_0 \exp[(\frac{T_M}{T})^p]$, with $p = 1/3$ for Mott hopping ($T_0 = T_M$) and $p = 1/2$ for Efros–Shklovskii (ES) hopping ($T_0 = T_{ES}$) [3–5]. Over the fitted range both laws describe the data reasonably well, but the Mott law gives a slightly better fit. Since this difference is small over less than one decade in temperature, the fit quality alone does not allow us to exclude the ES law. The Mott law used in the main text is therefore chosen based on the fit quality together with the physical arguments discussed below.

In two dimensions, $k_B T_M \simeq 13.8/(g\xi^2)$ [4], where $g$ is the density of localized states at the Fermi level and $\xi$ the localization length. In the Mott regime of a gate-screened system, the Coulomb gap is filled and the density of states at the Fermi level saturates at $g(0) = \alpha\kappa/(e^2 d)$ [6,7], where $\alpha \approx 0.1$ is a numerical constant estimated in Ref. [6]. For the gate stack used here, $d = 120$ nm and $\kappa \approx 17.4$ (capacitance-weighted average of the semiconductor and $HfO_2$ dielectric constants), this gives $g(0) \approx 1.0 \times 10^{12}$ $cm^{-2}$ $eV^{-1}$, hence $\xi \approx 350$ nm with $T_M = 130$ K. The screened Mott regime is established when the hopping length exceeds the screening length $2d \approx 240$ nm [7]. With the typical hopping length $R \approx \frac{1}{3} \xi (T_M/T)^{1/3}$ [7], this yields $R \approx 270$ nm at 10 K and 470 nm at 2 K, so that the screened Mott regime is plausible over the whole temperature range.